\pdfoutput=1
\documentclass{llncs}
\usepackage{microtype}
\usepackage{amssymb}
\usepackage{isomath}
\usepackage{mathtools}
\usepackage[hidelinks]{hyperref}

\DeclareMathOperator{\proj}{proj}
\DeclareMathOperator{\Span}{span}
\DeclarePairedDelimiter{\abs}{\lvert}{\rvert}
\DeclarePairedDelimiter{\norm}{\lVert}{\rVert}
\DeclarePairedDelimiter{\chev}{\langle}{\rangle}
\DeclarePairedDelimiter{\paren}{(}{)}
\DeclarePairedDelimiter{\curly}{\{}{\}}
\newcommand{\inner}[2]{\chev{#1,#2}}
\renewcommand{\b}{\vec{b}}
\newcommand{\e}{\vec{e}}
\newcommand{\m}{\vec{m}}
\newcommand{\x}{\vec{x}}
\newcommand{\y}{\vec{y}}
\newcommand{\Z}{\mathbb{Z}}

\begin{document}
\title{Optimal LLL requires exponential time}
\author{Curtis Bright}
\institute{University of Waterloo}
\maketitle

\begin{abstract}
The widely used LLL lattice basis reduction algorithm
uses a slack parameter $\delta\leq1$, where larger values of $\delta$ provide
more strongly reduced lattice bases.  The LLL algorithm was introduced
in 1982 and proven to run in polynomial time for all fixed $\delta<1$.
It has since remained unknown if the LLL algorithm with optimal slack parameter $\delta=1$
runs in polynomial time as well, though Akhavi (2000) and Lenstra (2001)
proved the optimal LLL algorithm runs in polynomial time in fixed lattice dimension.
In this work, we
provide a family of lattice bases on which the optimal LLL algorithm
takes exponential time in the dimension of the lattice.
\end{abstract}

\section{Introduction}\label{sec:intro}

A \emph{lattice} is a discrete additive subgroup of Euclidean space. Computationally, a lattice is normally represented by the set of all integer
linear combinations of a set of linearly independent basis vectors.
For simplicity, we assume basis vectors have integer entries.
For example, if $\b_1$, $\dotsc$, $\b_n\in\Z^n$ are linearly independent vectors
then $\curly[\big]{\,\sum_{i=1}^n e_i \b_i : e_i \in \Z \,}$ is the lattice generated by the basis vectors.
Lattices have a wealth of applications, and from a computational standpoint
one of their most important properties is that there exist efficient \emph{lattice basis reduction algorithms}---algorithms that given an arbitrary basis of a lattice can transform it into a so-called reduced basis, one with nicer properties.  In particular, reduced bases consist of relatively short vectors that are roughly orthogonal.

Hermite proposed the first notion of lattice basis reduction working in arbitrary dimension in 1847.
In fact, he proposed two notions (with corresponding algorithms),
and several other notions of basis reduction were proposed in the 1800s.
An issue with these proposed notions is that
as the dimension of the lattice grows it seemingly becomes infeasible to
compute reduced bases---though
surprisingly it is still unknown if Hermite's algorithms run in polynomial time~\cite{Nguyen2009}.
A breakthrough occurred in 1982, when Lenstra, Lenstra, and Lov\'asz~\cite{Lenstra1982}
discovered a notion of lattice reduction which is efficient to compute while still having good theoretical properties
such as providing an approximation to the shortest nonzero lattice vector.
Their reduction algorithm, now known as the LLL algorithm,
runs in polynomial time in both the dimension of the lattice and the bitlengths of the basis entries.

LLL is a remarkably simple algorithm, consisting of two key steps,
size reduction of a basis vector $\b_k$ against the previous basis vectors $\b_1$, $\dotsc$, $\b_{k-1}$,
and the swapping of two adjacent basis vectors $\b_k$ and $\b_{k+1}$ (see Section~\ref{sec:prelims}).
For the purposes of the present work, we will mostly be concerned with the swapping step.
The condition determining if a swap occurs is controlled by a slack parameter $\delta\in(1/4,1]$.
As $\delta$ increases the reduction becomes stronger, but typically takes longer.
Lenstra--Lenstra--Lov\'asz show that LLL runs in polynomial time for all fixed $\delta\neq1$,
but leave open the running time behavior of the optimal LLL algorithm where $\delta=1$.
Despite this, Lagarias and Odlyzko~\cite{Lagarias1985}
implemented the optimal LLL algorithm (using floating-point arithmetic) and noted that
it still seemed to give good performance:
\begin{quote}
\emph{In the case $y = 1$, the algorithm is not proved to run in polynomial time;
however, in practice, it takes about three times as long as the algorithm with $y = \frac{3}{4}$.} 
\end{quote}

As of Nov.~2026, it was still unknown if the optimal LLL algorithm runs in polynomial time.
Denoting the maximum length of the input basis vectors $\b_1$, $\dotsc$, $\b_n$ by $M$, the usual
analysis of the LLL algorithm shows that LLL requires at most $M^{n(n-1)}$ swaps.
Additionally, Akhavi~\cite{Akhavi2000,Akhavi2003} and Lenstra~\cite{Lenstra2001} were able to show
in fixed dimension the optimal LLL algorithm runs in polynomial time.
In particular,
Akhavi shows optimal LLL will use at most $O(A^{n^3}\log M)$ swaps for all $A>(4/3)^{1/12}$.
Lenstra studies directed paths in the reduction graph of a rank-$n$ lattice and
his results imply the optimal LLL algorithm will use at most
$B(n)\paren[\big]{1+\binom{n}{2}\log M}$ swaps,
where $B(n)$ is a function that may be taken to be $(4/3)^{n^3\mspace{-1.5mu}/(12+o(1))}$ as $n\to\infty$.  He states:
\begin{quote}
\emph{\dots if one wishes such an algorithm to run in polynomial time, one may want to bound $B(n)$ by a polynomial function of~$n$. I do not know whether this is possible.}
\end{quote}
In this work, we answer Lenstra's question in the negative. Each swap made by the optimal LLL algorithm corresponds to a directed edge in Lenstra's reduction graph.
We show the existence of rank-$n$ lattice bases whose basis vectors
have length $O(n^48^n)$ and on which optimal LLL uses $\Theta(2^{n/2})$ many swaps,
so there exist exponentially long paths in its reduction graph.

The lattice basis construction itself, along with the key properties that make the construction work,
is described in Section~\ref{sec:construction},
with some technical proofs postponed to Section~\ref{sec:proofs}.
The exponential bound is derived via the analysis of a peculiar
sorting algorithm that we designed specifically to model the behavior of optimal LLL
on the lattice basis described in Section~\ref{sec:construction}.
This way, we directly analyze the
number of swaps of a relatively simple sorting algorithm without needing to worry about the intricacies
of the LLL swapping condition.

\paragraph{AI Usage Declaration.}
The lattice basis given in Section~\ref{sec:construction}
was found by ChatGPT Astra 6.3 in Dec.~2026 after prompting
by the author.  The construction found by Astra is quite
fascinating, and so the author had Astra
write an explanation of how the construction worked.
This current paper is a human-written exposition of the author's understanding
that was written while he worked through Astra's exposition.
Astra was used for proofreading, but all fault for any remaining errors
lies with the author.

\paragraph{Note added in revision.}
Just prior to releasing this document, the author was made aware of a
recently posted preprint~\cite{cryptoeprint:2026/3400}
containing a different construction for which optimal LLL
uses exponentially many swaps.

\section{LLL swaps and gnome sort}\label{sec:prelims}

To begin, we fix some standard notation: $P\coloneqq\Span(\b_1,\dotsc,\b_k)$ denotes the real subspace
spanned by the vectors $(\b_1, \dotsc, \b_k)$,
$P^\bot$ denotes the orthogonal complement of $P$,
and $\proj_{P^\bot}(\x)$ denotes the projection of $\x$ onto $P^\bot$.
Let $\b^*_i\coloneqq\proj_{\Span(\b_1,\dotsc,\b_{i-1})^\bot}(\b_i)$ denote the
Gram--Schmidt orthogonalization of~$\b_i$, and $\mu_{ij}\coloneqq\langle\b_i,\b^*_j\rangle/\norm{\b^*_j}^2$ denote the Gram--Schmidt
coefficients, so $\b_i = \b^*_i + \sum_{j=1}^{i-1}\mu_{ij}\b_j^*$.

A basis $(\b_1,\dotsc,\b_n)$ is said to be \emph{size reduced} when $\abs{\mu_{ij}}\leq1/2$ for all $j<i$,
and is said to be \emph{LLL reduced} if it
is size reduced and satisfies the \emph{Lov\'asz condition}, asserting that
\[ \delta\norm{\proj_{\Span(\b_1,\dotsc,\b_{k-1})^\bot}(\b_k)}^2 \leq \norm{\proj_{\Span(\b_1,\dotsc,\b_{k-1})^\bot}(\b_{k+1})}^2 \]
for all $k=1$, $\dotsc$, $n-1$.  That is, the Lov\'asz condition when $\delta=1$ says that
the lengths of the vectors $\b_k$ and $\b_{k+1}$ (when projected orthogonally to the subspace
spanned by the vectors $\b_1$, $\dotsc$, $\b_{k-1}$) are always arranged in increasing order.

The LLL algorithm alternates between performing size reductions and checking the Lov\'asz condition.
Its progress is tracked by an integer $k$ saying the first $k$ basis vectors are LLL reduced.
To proceed, the LLL algorithm updates $\b_{k+1}$ to be size reduced (by shifting $\b_{k+1}$ by appropriate multiples
of $\b_{k}$, $\dotsc$, $\b_1$), and then checks if the
vectors $\b_k$ and $\b_{k+1}$ violate the Lov\'asz condition.  If so, LLL performs
a swap of the basis vectors $\b_k$ and $\b_{k+1}$ and decreases $k$; otherwise, it increases $k$
and the process repeats until $k=n$ meaning that the entire basis is now
LLL reduced and the algorithm terminates.

The $\delta$
parameter adds a little slack into the Lov\'asz condition, making the left-hand side of
the Lov\'asz condition a little smaller and
making it easier for the condition to be satisfied.
Consequently, when $\delta<1$ sometimes $\b_k$ and $\b_{k+1}$ may not be swapped, even when
their norms after orthogonal projection to $\b_1$, $\dotsc$, $\b_{k-1}$ are not in increasing order.
However, for the purposes of this paper, we set $\delta=1$ to use the optimal Lov\'asz condition.

Note that by design the LLL algorithm always swaps the \emph{first} pair
of basis vectors needing swapping, i.e., the pair $(\b_k,\b_{k+1})$ for the
minimal index $k$ failing Lov\'asz's condition.  In this way the LLL algorithm
is similar to \emph{gnome sort}, the sorting algorithm that imagines a list
$(b_1,\dotsc,b_n)$ being sorted by a gnome that repeatedly
finds the first adjacent pair $(b_k,b_{k+1})$ of out-of-order items, swaps those items, and
repeats this until no pairs are out-of-order.
In the worst case, gnome sort uses $\Theta(n^2)$ swaps.  For example,
sorting the list $(1,\dotsc,n)$ in descending order using gnome sort requires
$\Theta(n^2)$ swaps.

A crucial difference between gnome sort and the LLL algorithm is that when
basis vectors are being compared in the Lov\'asz condition, the lengths of the basis
vectors are not compared directly; they are only compared after projecting the basis
vectors orthogonal to the preceding basis vectors.  This means that a pair
$\b_k$ and $\b_{k+1}$ may satisfy the Lov\'asz condition when preceded by certain basis vectors
$(\b_1,\dotsc,\b_{k-1})$, and yet fail the Lov\'asz condition when preceded by other
basis vectors.
Consequently, the same pair of vectors can be swapped multiple times throughout the
execution of the LLL algorithm.
The crucial idea underlying the exponential swap construction is to find a lattice
basis under which the relative ordering of the norms of $\proj_{P^\bot}(\b_k)$ and 
$\proj_{P^\bot}(\b_{k+1})$ methodically switches back and forth as the subspace
$P=\Span(\b_1,\dotsc,\b_{k-1})$ changes.

To motivate the analysis of the exponential swap construction, we introduce a peculiar variant of gnome sort
that we term \emph{indecisive gnome sort}.  Indecisive gnome sort starts like
normal gnome sort, where the gnome by default sorts items in descending order.
However, during the process of sorting the gnome
may sometimes decide to switch to sorting items in ascending order.  The gnome's decision rule
goes as follows: when comparing the items $b_k$ and $b_{k+1}$, look
at the preceding items $(b_1, \dotsc, b_{k-1})$ that are larger than
both $b_k$ and $b_{k+1}$.  If a strict majority of those items are odd, sort
in ascending order; otherwise, sort in descending order.

Needless to say, indecisive gnome sort is not an algorithm one would ever
want to use in practice as it was deliberately designed to result in poor performance.
As a simple example,
consider sorting the digits of 1234 in descending order.  Traditional gnome sort
makes the swaps
\[ 1234 \to \underbar{21}34 \to 2\underbar{31}4 \to \underbar{32}14 \to 32\underbar{41} \to 3\underbar{42}1 \to \underbar{43}21 . \]
Indecisive gnome sort starts the same way, but at $3214$ the middle two
items get swapped into \emph{ascending} order
because a majority of the items preceding 2 and larger than 2 (i.e., just the digit 3)
are odd.  In full, indecisive gnome sort makes the swaps
\[ 1234 \to \underbar{21}34 \to 2\underbar{31}4 \to \underbar{32}14 \to 3\underbar{12}4 \to 31\underbar{42} \to 3\underbar{41}2 \to \underbar{43}12 \to 43\underbar{21} . \]
In this case, only for a single swap did the gnome switch to sorting
in ascending order.
In every other swap
there were either no items both larger than the items being swapped and preceding them,
or, in the case of the final swap, there were an equal number of even and odd items
(4 and 3) both larger than the items being swapped and preceding them.

We now demonstrate that indecisive gnome sort can take an exponential number of swaps.
In Section~\ref{sec:construction}, we provide an explicit family of lattice bases on which optimal LLL
models exactly the swaps occurring in the proof of the following theorem.

\begin{theorem}\label{thm:gnome}
Indecisive gnome sort run on the list $(1,\dotsc,n)$ requires $\Theta(2^{n/2})$ swaps.
\end{theorem}

\begin{proof}
Let $T_n$ denote the number of swaps that indecisive gnome sort uses on $(1,\dotsc,n)$, so
$T_2=1$.  First, we assume $n$ is even.

Proceeding inductively, in order to sort $(1,\dotsc,n)$ gnome sort first sorts $(1,\dotsc,n-2)$, requiring
$T_{n-2}$ swaps and ending with the list $(n-2,\dots,1,n-1,n)$.  Since $n-1$ is larger than all preceding
items, the next $n-2$ swaps bring $n-1$ to the front, ending with the list
$(n-1,\dotsc,1,n)$.

Now, $n-1$ is odd, at the front of the list, and larger than the next $n-2$ items, so it now starts
to bias the gnome to sort in ascending order.  In fact, the next $\binom{n-2}{2}$
swaps correspond exactly with the swaps normal gnome sort would use to sort the reverse sorted list $(n-2,\dotsc,1)$
in ascending order.  For these swaps, every single one involves swapping an item larger
than all of its preceding items (with the sole exception of the initial item $n-1$), so no swaps here
sort in descending order.  At the end of this stretch, the list is $(n-1,1,\dotsc,n-2,n)$.

Since $n$ is larger than all preceding items, the next $n-1$ swaps bring $n$ to the front,
ending with the list $(n,n-1,1,\dotsc,n-2)$.  Finally, the last $n-2$ items are sorted in
descending order. Because $n$ and $n-1$ have opposite parity, their influence cancels out
and the swaps made will exactly correspond to sorting $(1,\dotsc,n-2)$ using indecisive gnome sort
and therefore requires $T_{n-2}$ swaps to reach the final sorted list $(n,\dotsc,1)$.

Altogether, we find $T_n = 2T_{n-2} + \binom{n-2}{2} + 2n - 3 = 2T_{n-2} + \frac{1}{2}n(n-1)$.
This recurrence has closed-form solution $T_n=10\cdot2^{n/2}-\frac{1}{2}(n^2+7n+20)=\Theta(2^{n/2})$.
If $n$ is odd, indecisive gnome sort will use $\Theta(2^{n/2})$ swaps to sort the first
$n-1$ items, ending with $(n-1,\dotsc,1,n)$, then use $n-1$ swaps to bring $n$ to the front,
and finally use $\binom{n-1}{2}$ swaps to sort the last $n-1$ entries in ascending order, thus
taking $\Theta(2^{n/2})$ swaps and ending with the list $(n,1,\dotsc,n-1)$.\qed
\end{proof}

\section{Lattice construction}\label{sec:construction}

Let $n\geq5$, and let $\e_1$, $\dotsc$, $\e_{n+1}$ be the
standard basis of $\mathbb{R}^{n+1}$. We define
$Q\coloneqq n^38^{n+1}$, and
\[ \b_a \coloneqq nQ\e_a + 2n8^{a-1}\sum_{p=a+1}^{n}(-1)^p\e_p + (Q-8^{a-1})\e_{n+1} \quad\text{for $1\leq a\leq n$}. \]
For example, for $n=5$ we have $Q=5^3\cdot8^6=32{,}768{,}000$, and a lattice whose basis vectors
are the rows of the matrix
\[ \begin{bmatrix}\b_1\\ \b_2\\ \b_3\\ \b_4\\ \b_5 \end{bmatrix} = \begin{bmatrix}
5Q & 10 & -10 & 10 & -10 & Q-1 \\
0 & 5Q & -80 & 80 & -80 & Q-8 \\
0 & 0 & 5Q & 640 & -640 & Q-64 \\
0 & 0 & 0 & 5Q & -5120 & Q-512 \\
0 & 0 & 0 & 0 & 5Q & Q-4096
\end{bmatrix} . \]
The $-8^{a-1}$ perturbations in the final column are designed to
establish a default preference for making LLL want to sort the vectors in descending order
(i.e., the lattice basis vectors are deliberately ordered to be ``reversed''
from the perspective of LLL reduction).  Because of this, the LLL algorithm naturally wants to swap
the initial vectors to the back of the basis.  The other $\pm2n8^{a-1}$ perturbations are designed
to influence the Lov\'asz condition in alternating ways---if a vector of large odd index is swapped to
the front of the basis, projecting orthogonally to it reverses the natural inclination, making
LLL now want to swap the initial vectors back to the front of the basis where they started.  Similarly,
swapping a vector of large even index to the front of the basis will reverse the impact that a vector
of large odd index had.

In order to analyze the running of LLL on such a basis, the most important quantity to analyze is
$\norm{\proj_{P^\bot}(\b_a)}^2$ where $P$ is the subspace spanned by a subset of the basis vectors and $\b_a$
is a basis vector not in $P$.
By abuse of notation, we will write $P\subseteq\{1,\dotsc,n\}$ as shorthand for $\Span(\{\,\b_p:p\in P\,\})$.
The following proposition provides an expression for $\norm{\proj_{P^\bot}(\b_a)}^2$ with a bounded error term $\epsilon_a(P)$.
\begin{proposition}\label{prop:main}
For every $P\subseteq\{1,\ldots,n\}$ and $a\in\{1,\ldots,n\}\setminus P$,
\[ \norm{\proj_{P^\bot}(\b_a)}^2 = C(P) + \frac{2n^2Q}{n^2+\abs{P}}c_a(P) + \epsilon_a(P), \]
where $C(P) \coloneqq n^2Q^2 + \norm{\proj_{P^\bot}(Q\e_{n+1})}^2$, $\abs{\epsilon_a(P)} \leq Q8^{a-2}$, and
\begin{align*}
c_a(P) &\coloneqq 8^{a-1}\biggl(-1 + 2\sum_{\substack{p\in P\\p>a}}(-1)^{p-1}\biggr) + 2(-1)^{a-1}\sum_{\substack{p\in P\\p<a}}8^{p-1} .
\end{align*}
\end{proposition}
The proof of Proposition~\ref{prop:main} is technical (see Section~\ref{sec:proofs}),
and the majority of work is establishing the bound on the error term.
Proposition~\ref{prop:main} forms the basis of our analysis of the optimal LLL
algorithm run on $(\b_1,\dotsc,\b_n)$, as it allows us to determine
when swaps occur (as checking the Lov\'asz condition involves needing to
know the quantities $\norm{\proj_{P^\bot}(\b_a)}^2$ for $a\in\{1,\dotsc,n\}$).
In general, LLL also performs size reductions during which the basis vectors
get modified.  After subsequent swaps, the subspace $P$ used in the Lov\'asz condition
might not be expressible in the form $\Span(\{\,\b_p:p\in P\,\})$ where the
$\b_p$ are \emph{original} basis vectors.  However, this is not an issue
here, since in fact none of the size reductions the LLL algorithm performs
while reducing this basis change the basis vectors.
We state this in the following proposition whose proof appears
in Section~\ref{sec:proofs}.

\begin{proposition}\label{prop:sizereduce}
All permutations of the vectors $(\b_1,\dotsc,\b_n)$ are size reduced.
\end{proposition}

As a result of Propositions~\ref{prop:main} and~\ref{prop:sizereduce},
checking the Lov\'asz condition can be dramatically simplified.  If
$(\b_{\pi(1)},\dotsc,\b_{\pi(n)})$ is the current reordered basis, a Lov\'asz
check between $\b_{\pi(k)}$ and $\b_{\pi(k+1)}$
can be reduced to comparing the values of $c_{\pi(k)}(P)$ and $c_{\pi(k+1)}(P)$
where $P\coloneqq\{\pi(1),\dotsc,\pi(k-1)\}$.  Even simpler, the exact values
of $c_{\pi(k)}(P)$ and $c_{\pi(k+1)}(P)$ do not need to be known.
Setting $j\coloneqq\max(\pi(k),\pi(k+1))$, only the leading term of $c_{j}(P)$
needs to be known, and this only depends on the parities of the items in $P$ larger than $j$.
The following proposition makes this explicit.
\begin{proposition}\label{prop:equiv}
For all $i<j$ with $i$, $j\notin P$,
\begin{align*}
\norm{\proj_{P^\bot}(\b_i)}^2<\norm{\proj_{P^\bot}(\b_j)}^2 &\quad\text{if and only if}\quad c_i(P)<c_j(P) \\
&\quad\text{if and only if}\quad 1\leq \sum_{\substack{p\in P\\p>j}}(-1)^{p-1} .
\end{align*}
\end{proposition}
Again, the proof is in Section~\ref{sec:proofs}.
Assuming the truth of Proposition~\ref{prop:equiv} allows us to prove the
next proposition which shows that the swaps performed by
optimal LLL on $(\b_1,\dotsc,\b_n)$ follows exactly
indecisive gnome sort's swapping rule.

\begin{proposition}\label{cor:final}
Say LLL is run on the initial basis
$(\b_1,\dotsc,\b_n)$.
During a Lovász condition check, say the basis has been reordered to
$(\b_{\pi(1)},\dotsc,\b_{\pi(n)})$, with $k\in\{1,\dotsc,n-1\}$ representing the index used in the Lov\'asz check, where
$\b_{\pi(k)}\coloneqq \b_j$ and $\b_{\pi(k+1)}\coloneqq \b_i$.
If a strict majority of $\{\,\pi(p):1\leq p<k, \pi(p) > \max(i,j)\,\}$ are odd,
a swap is performed if $j>i$; otherwise, a swap is performed if $i>j$.
\end{proposition}

\begin{proof}
Let $P\coloneqq\Span(\b_{\pi(1)},\dotsc,\b_{\pi(k-1)})$, so the Lovász condition check will perform a swap exactly when
$\norm{\proj_{P^\bot}(\b_{\pi(k)})}^2 > \norm{\proj_{P^\bot}(\b_{\pi(k+1)})}^2$.
Assuming $i<j$ for now, by Proposition~\ref{prop:equiv} a swap will occur exactly when
\[ 1 \leq \sum_{\substack{1\leq p<k\\ \pi(p)>j}}(-1)^{\pi(p)-1} , \]
and this is true exactly when a strict majority of $\{\,\pi(p):1\leq p<k, \pi(p) > j\,\}$ are odd.
On the other hand, if $i>j$, the same argument shows that a swap will occur exactly when it is not
the case a strict majority of $\{\,\pi(p):1\leq p<k, \pi(p) > i\,\}$ are odd (the contrapositive
of the otherwise condition in the proposition).
In both cases $i>j$ and $j>i$ the proposition holds.\qed
\end{proof}

\begin{theorem}
Optimal LLL takes $\Theta(2^{n/2})$ swaps when run on
the lattice basis $(\b_1,\dotsc,\b_n)$.
\end{theorem}

\begin{proof}
As a consequence of Proposition~\ref{cor:final}, optimal
LLL when run on the lattice basis $(\b_1,\dotsc,\b_n)$ has a sequence of swaps
exactly corresponding to those taken by indecisive gnome sort to sort the list $(1,\dotsc,n)$.
As shown in Theorem~\ref{thm:gnome}, this uses $\Theta(2^{n/2})$ swaps.\qed
\end{proof}

\section{Technical proofs}\label{sec:proofs}

In this section we provide proofs of Propositions~\ref{prop:main}, \ref{prop:sizereduce}, and~\ref{prop:equiv},
along with a number of lemmas that are useful in their proofs.
In this section, we use the shorthand
\[ R_{ij} \coloneqq 8^{i+j-2}(1+4n^2(n-\max(i,j))) . \]

\begin{lemma}\label{lem:inner}
For $a\neq p$,
\[
 \inner{\b_a-Q\e_{n+1}}{\b_p}
 = -Q8^{a-1}+2n^2Q(-1)^{\max(a,p)}8^{\min(a,p)-1}+R_{ap}.
\]
\end{lemma}

\begin{proof}
First, suppose $a<p$, so the first nonzero product between entries
of $\b_a$
and $\b_p$ occurs at position $p$ and is equal to $nQ\cdot(-1)^{p}2n8^{a-1}$.
The next $n-p$ products between entries of $\b_a$ and $\b_p$ are each
$(2n)^28^{a+p-2}$, since their signs always match. The final product
between $\b_a-Q\e_{n+1}$ and $\b_p$ contributes $-8^{a-1}(Q-8^{p-1})$.
Thus,
\begin{align*}
\inner{\b_a-Q\e_{n+1}}{\b_p} &= 2n^2Q(-1)^p8^{a-1} + 4n^2(n-p)8^{a+p-2} - 8^{a-1}(Q-8^{p-1}) \\
&= -Q8^{a-1} + 2n^2Q(-1)^p8^{a-1} + 8^{a+p-2}(1+4n^2(n-p)) \\
&= -Q8^{a-1} + 2n^2Q(-1)^p8^{a-1} + R_{ap} .
\end{align*}
Conversely, if $p<a$, the final column contributes the same amount but
there are now $n-a$ nonzero products equal to $(2n)^28^{a+p-2}$ and the
first nonzero product is $2n^2Q(-1)^a8^{p-1}$.  Thus,
\begin{align*}
\inner{\b_a-Q\e_{n+1}}{\b_p} &= 2n^2Q(-1)^a8^{p-1} + 4n^2(n-a)8^{a+p-2} - 8^{a-1}(Q-8^{p-1}) \\
&= -Q8^{a-1} + 2n^2Q(-1)^a8^{p-1} + 8^{a+p-2}(1+4n^2(n-a)) \\
&= -Q8^{a-1} + 2n^2Q(-1)^a8^{p-1} + R_{ap} .
\end{align*}
In either case, the middle term is equal to $2n^2Q(-1)^{\max(a,p)}8^{\min(a,p)-1}$.\qed
\end{proof}

\begin{lemma}\label{lem:norm}
$\norm{\b_a}^2 = (n^2+1)Q^2 - 2Q8^{a-1} + R_{aa}$.
\end{lemma}

\begin{proof}
By the orthonormality of the standard basis $\e_1$, $\dotsc$, $\e_{n+1}$,
\begin{align*}
 \norm{\b_a}^2
 &=n^2Q^2+4n^2(n-a)8^{2a-2}+(Q-8^{a-1})^2\\
 &=(n^2+1)Q^2-2Q8^{a-1}+\bigl(1+4n^2(n-a)\bigr)8^{2a-2}.
\end{align*}
The last term is $R_{aa}$.\qed
\end{proof}

\begin{lemma}\label{lem:geo}
Let $\m$ be the midpoint of $\proj_P(\x)$ and $\proj_P(\y)$. Then
\[ \norm{\proj_{P^\bot}(\x)}^2 = \norm{\proj_{P^\bot}(\y)}^2 + \norm{\x}^2 - \norm{\y}^2 - 2\inner{\x-\y}{\m} . \]
\end{lemma}

\begin{proof}
By the Pythagorean theorem,
\begin{align*}
 \norm{\x-\m}^2
 &=\norm{\proj_{P^\bot}(\x)}^2+\norm{\proj_P(\x)-\m}^2,\\
 \norm{\y-\m}^2
 &=\norm{\proj_{P^\bot}(\y)}^2+\norm{\proj_P(\y)-\m}^2.
\end{align*}
The last terms are equal since $\m$ is the midpoint. Subtracting and
expanding gives $\norm{\proj_{P^\bot}(\x)}^2-\norm{\proj_{P^\bot}(\y)}^2$ equals
\begin{align*}
 \norm{\x-\m}^2-\norm{\y-\m}^2
 &= (\norm{\x}^2-2\inner{\x}{\m}+\norm{\m}^2) - (\norm{\y}^2-2\inner{\y}{\m}+\norm{\m}^2) \\
 &=\norm{\x}^2-\norm{\y}^2-2\inner{\x-\y}{\m}. \tag*{\qed}
\end{align*}
\end{proof}

\setcounter{proposition}{0}
\begin{proposition}
For every $P\subseteq\{1,\ldots,n\}$ and $a\in\{1,\ldots,n\}\setminus P$,
\[ \norm{\proj_{P^\bot}(\b_a)}^2 = C(P) + \frac{2n^2Q}{n^2+\abs{P}}c_a(P) + \epsilon_a(P), \]
where $C(P) \coloneqq n^2Q^2 + \norm{\proj_{P^\bot}(Q\e_{n+1})}^2$, $\abs{\epsilon_a(P)} \leq Q8^{a-2}$, and
\begin{align*}
c_a(P) &\coloneqq 8^{a-1}\biggl(-1 + 2\sum_{\substack{p\in P\\p>a}}(-1)^{p-1}\biggr) + 2(-1)^{a-1}\sum_{\substack{p\in P\\p<a}}8^{p-1} .
\end{align*}
\end{proposition}

\begin{proof}
Using Lemma~\ref{lem:geo} with $\x=\b_a$ and $\y=Q\e_{n+1}$ and writing
the midpoint as $\m=\sum_{p\in P}\alpha_p\b_p$, we obtain by
Lemma~\ref{lem:norm}
\begin{align*}
 \norm{\proj_{P^\bot}(\b_a)}^2
 &=\norm{\proj_{P^\bot}(Q\e_{n+1})}^2+\norm{\b_a}^2-Q^2
   -2\inner{\b_a-Q\e_{n+1}}{\m}\\
 &= C(P)-2Q8^{a-1}+R_{aa}
   -2\sum_{p\in P}\alpha_p\inner{\b_a-Q\e_{n+1}}{\b_p}.
\end{align*}
If we set all the perturbations $8^{i-1}$ to zero (so the $a$th basis vector
would be exactly $nQ\e_a+Q\e_{n+1}$), all projection
coefficients $\alpha_p$ of $\m$ turn out to be
exactly $\lambda\coloneqq 1/(n^2+\abs{P})$.
Indeed, the midpoint
before projection is then $(nQ/2)\e_a+Q\e_{n+1}$, and subtracting
$\lambda$ times each basis vector in $P$ gives
\[ \frac{nQ}{2}\e_a - \lambda nQ\sum_{p\in P}\e_p + (1-\abs{P}\lambda)Q\e_{n+1} \]
which a direct computation shows has a zero inner product with all the (unperturbed) vectors in $P$
and therefore lies in $P^\bot$.

Write $\alpha_p=\lambda+(\alpha_p-\lambda)$, so the parenthesized
expression is the amount the projection coefficients are impacted
by the perturbations.
Applying
Lemma~\ref{lem:inner}, the expression for $\norm{\proj_{P^\bot}(\b_a)}^2$
becomes (ignoring the terms
$C(P)$, $R_{aa}$, and those with $R_{ap}$ or $\alpha_p-\lambda$)
\begin{align*}
 &-2Q8^{a-1}(1-\abs{P}\lambda)
 -4n^2Q\lambda\sum_{p\in P}(-1)^{\max(a,p)}8^{\min(a,p)-1}\\
 &\qquad=2n^2Q\lambda\biggl(-8^{a-1}
 -2\sum_{p\in P}(-1)^{\max(a,p)}8^{\min(a,p)-1}\biggr)
 =2n^2Q\lambda c_a(P).
\end{align*}
Here $1-\abs{P}\lambda=n^2\lambda$, and the last equality follows by
splitting the sum at $a$. The exact error is therefore
\begin{equation*}
 \epsilon_a(P)
 =R_{aa}-2\sum_{p\in P}\alpha_p R_{ap}-2\sum_{p\in P}(\alpha_p-\lambda)\bigl(\inner{\b_a-Q\e_{n+1}}{\b_p}-R_{ap}\bigr).
\end{equation*}

We first bound the remainders. Since $\max(a,p)\geq p$ and $1+4(n-p)\leq 8^{n-p}$,
\begin{equation*}%
 0\leq R_{ap}\leq n^2 8^{a+p-2}\bigl(1+4(n-p)\bigr)
 \leq n^2 8^{n+a-2}
\end{equation*}
for all $a$ and $p$.
Lemma~\ref{lem:inner} and $\min(a,p)\leq a$ give for $p\neq a$
\[
 \abs[\big]{\inner{\b_a-Q\e_{n+1}}{\b_p}-R_{ap}} \leq Q8^{a-1}(1+2n^2) .
\]
The absolute value of the error $\epsilon_a(P)$ is therefore
\begin{equation} \label{eq:error}
\abs{\epsilon_a(P)} \leq n^28^{n+a-2} + 2n^28^{n+a-2}\sum_{p\in P}\abs{\alpha_p} + 2Q8^{a-1}(1+2n^2)\sum_{p\in P}\abs{\alpha_p-\lambda} . \end{equation}

We now bound the projection coefficients $\alpha_p$.
Note that
$\inner{Q\e_{n+1}}{\b_p}=Q^2-Q8^{p-1}$. Adding this to the identity
in Lemma~\ref{lem:inner} gives, for $a\neq p$,
\[
 \inner{\b_a}{\b_p} = Q^2-Q(8^{a-1}+8^{p-1}) + 2n^2Q(-1)^{\max(a,p)}8^{\min(a,p)-1}+R_{ap}.
\]
The unperturbed basis vectors'
inner products are $Q^2$
for distinct rows and are $Q^2(n^2+1)$
for equal rows.
The absolute change
in the inner product of distinct $\b_a$ and $\b_p$
caused by the perturbations is
$\abs{\inner{\b_a}{\b_p}-Q^2}$, and is at most
\[
 2Q8^{n-1}+2n^2Q8^{n-2} + n^28^{2n-2}
 =n^2Q8^{n-1}\Bigl(\frac{2}{n^2}+\frac14+\frac1{8^2n^3}\Bigr)
 <n^2Q8^{n-1} = \frac{Q^2}{8^2n} .
\]
Here the first term used $8^{a-1}+8^{p-1}\leq2\cdot8^{n-1}$ and
the second used $\min(a,p)\leq n-1$ for $a\neq p$.
A similar computation shows the same bound on the errors
caused by the perturbations holds when $a=p$, i.e.,
$\abs[\big]{\norm{\b_a}^2-Q^2(n^2+1)}\leq {Q^2}/({8^2n})$.

By the definition of projection, $(\b_a+Q\e_{n+1})/2-\m$ must be
orthogonal to all vectors in $P$.  Thus for all $p\in P$
\[\Bigl\langle(\b_a+Q\e_{n+1})/2-\sum_{q\in P}\alpha_q\b_q,\b_p\Bigr\rangle=0.\]
By linearity,
\[
\sum_{q\in P}\alpha_q\langle\b_q,\b_p\rangle=\frac12\langle\b_a+Q\e_{n+1},\b_p\rangle.
\]
Replacing the basis vectors by their unperturbed versions
(while leaving the coefficients $\alpha_q$ unchanged), makes the left-hand side
\[
\alpha_pQ^2(n^2+1)+Q^2\sum_{\substack{q\in P\\q\ne p}}\alpha_q = Q^2\Bigl(n^2\alpha_p+\sum_{q\in P}\alpha_q\Bigr),
\]
and makes the right-hand side
\[
\frac12\langle nQ\e_a+2Q\e_{n+1},nQ\e_p+Q\e_{n+1}\rangle=\frac12(2Q^2)=Q^2,
\]
since $a\notin P$.

The error on the right is at most ${Q^2}/({8^2n})$, since each inner
product individually has an absolute error at most this amount and the
inner products are each halved.
On the left, the error in each inner
product is multiplied by~$\alpha_q$.  By the triangle inequality, the total
error is at most $\sum_{q\in P}\abs{\alpha_q}{Q^2}/({8^2n})$.
The difference between the unperturbed left and right sides,
$Q^2(n^2\alpha_p+\sum_{q\in P}\alpha_q-1)$, has error
introduced by the perturbations of at most ${Q^2}/({8^2n})(\sum_{q\in P}\abs{\alpha_q}+1)$, so
dividing by $Q^2$,
\begin{equation}\label{eq:coeff}
 \abs[\bigg]{n^2\alpha_p+\sum_{q\in P}\alpha_q-1}
 \leq\frac{1}{8^2n}\paren[\bigg]{\sum_{q\in P}\abs{\alpha_q}+1}.
\end{equation}
Isolating $\alpha_p$,
\[
\begin{aligned}
\abs{n^2\alpha_p}
&=\textstyle \abs[\big]{\paren[\big]{n^2\alpha_p+\sum_{q\in P}\alpha_q-1}-\paren[\big]{\sum_{q\in P}\alpha_q-1}} \\
&\textstyle\leq\abs[\big]{n^2\alpha_p+\sum_{q\in P}\alpha_q-1}
+\abs[\big]{\sum_{q\in P}\alpha_q-1}\\
&\textstyle\leq\frac1{8^2n}\paren[\big]{\sum_{q\in P}\abs{\alpha_q}+1}
+\paren[\big]{\sum_{q\in P}\abs{\alpha_q}+1}\\
&\textstyle=(\frac{1}{8^2n}+1)\paren[\big]{\sum_{q\in P}\abs{\alpha_q}+1} .
\end{aligned}
\]
and summing the resulting bounds over all $p\in P$, dividing by $n^2$, and noting $\abs{P}\leq n$ gives
$\sum_{p\in P}\abs{\alpha_p}\leq (\frac{1}{8^2n^2}+\frac{1}{n})\paren[\big]{\sum_{q\in P}\abs{\alpha_q}+1}$.
For $n\geq4$ the coefficient is less than $1/3$, so
$3 \sum_{p\in P}\abs{\alpha_p} < \sum_{q\in P}\abs{\alpha_q}+1$
and it follows
\[ \sum_{q\in P}\abs{\alpha_q} < \frac{1}{2} . \] 

Substituting this into~\eqref{eq:coeff} gives
\[
 \abs[\bigg]{n^2\alpha_p+\sum_{q\in P}\alpha_q-1}
 \leq\frac{1}{8^2n}\paren[\bigg]{\frac{1}{2}+1} = \frac{3}{2\cdot8^2n} .
\]
Subtracting $n^2\lambda+\abs{P}\lambda-1=0$ inside the absolute
value gives
\[
\abs[\bigg]{n^2(\alpha_p-\lambda)+\sum_{q\in P}(\alpha_q-\lambda)}
 \leq\frac{3}{2\cdot8^2n} .
\]
Using $\abs{x}\leq\abs{x+y}+\abs{y}$, we obtain
\begin{align*}
n^2\abs{\alpha_p-\lambda} &\textstyle\leq \abs[\big]{n^2(\alpha_p-\lambda)+\sum_{q\in P}(\alpha_q-\lambda)} + \abs[\big]{\sum_{q\in P}(\alpha_q-\lambda)} \\
&\textstyle\leq \frac{3}{2\cdot8^2n} + {\sum_{q\in P}\abs{\alpha_q-\lambda}}
\end{align*}
Summing over $p$ and using $\abs{P}\leq n^2/4$, we obtain
\[
 n^2\sum_{p\in P}\abs{\alpha_p-\lambda}
 \leq \frac{3\abs{P}}{2\cdot8^2n}+\frac{n^2}{4}\sum_{q\in P}\abs{\alpha_q-\lambda} .
\]
Then dividing by $n^2$ and rearranging,
\[ \sum_{p\in P}\abs{\alpha_p-\lambda} \leq \frac{\abs{P}}{32n^3} . \]
Substituting the bounds on the projection coefficients into~\eqref{eq:error} yields
\begin{align*}
\abs{\epsilon_a(P)} &\leq 2n^28^{n+a-2} + 2Q8^{a-1}(1+2n^2)\frac{\abs{P}}{32n^3} \\
 &= \frac{n^2Q8^{a-1}+2Q8^{a-1}(1+2n^2)\abs{P}}{32n^3}\\
 &=\frac{Q8^{a-1}}{32n^3}\bigl(n^2+2(1+2n^2)\abs{P}\bigr)\\
 &< Q8^{a-2},
\end{align*}
since $\abs{P}\leq n-1$ and $n^2+2(1+2n^2)(n-1)<4n^3$.\qed
\end{proof}

\begin{proposition}
All permutations of the vectors $(\b_1,\dotsc,\b_n)$ are size reduced.
\end{proposition}

\begin{proof}
First, note that $\norm{\b_i}^2=\norm{\b^*_i}^2+\sum_{j=1}^{i-1}\mu_{ij}^2\norm{\b^*_j}^2$
by the orthogonality of the Gram--Schmidt vectors $\b^*_j$.  Thus,
$\norm{\b_i}^2\geq\norm{\b^*_i}^2+\mu_{ij}^2\norm{\b^*_j}^2$ for all $j<i$. Rearranging,
we have
\begin{equation}
\mu_{ij}^2\leq (\norm{\b_i}^2-\norm{\b^*_i}^2)/\norm{\b^*_j}^2 . \label{eg:mu}
\end{equation}

The \emph{determinant} of the lattice with basis matrix $B$ is given by $\sqrt{\det(BB^T)}$
or alternatively $\prod_{k=1}^n\norm{\b^*_k}$.
Since our basis
matrix has an upper-triangular $n\times n$ submatrix with constant diagonal $nQ$, we have
$\sqrt{\det(BB^T)}\geq(nQ)^n$.  It follows that
\[ (nQ)^n \leq \prod_{k=1}^n\norm{\b^*_k} \leq \norm{\b^*_i}\prod_{k\neq i}\norm{\b_k} \leq \norm{\b^*_i}\paren[\big]{\sqrt{n^2+1}Q}^{n-1} , \]
where the upper bound $\norm{\b_k}^2\leq(n^2+1)Q^2$ for all $1\leq k\leq n$ is from Lemma~\ref{lem:norm},
since $R_{kk}\leq n^38^{k+n-1}$.  Rearranging,
\[ \norm{\b^*_i}^2 \geq \frac{(nQ)^{2n}}{((n^2+1)Q^2)^{n-1}} > \frac{4}{5}(n^2+1)Q^2 , \]
since $n^{2n}\mspace{-1.5mu}/(n^2+1)^{n-1}>\frac{4}{5}(n^2+1)$ for all $n\geq5$.
Using this in \eqref{eg:mu},
\[ \mu_{ij}^2 \leq \frac{\norm{\b_i}^2-\norm{\b^*_i}^2}{\norm{\b^*_j}^2} < \frac{(n^2+1)Q^2-\frac{4}{5}(n^2+1)Q^2}{\frac{4}{5}(n^2+1)Q^2} = \frac{1}{4} . \]
Thus, $\abs{\mu_{ij}}<1/2$ for all $j<i$.  The argument works regardless of how the basis vectors
are permuted, so all permutations of $(\b_1,\dotsc,\b_n)$ are size reduced.\qed
\end{proof}

\begin{lemma}\label{lem:cdiff}
For $i<j$ with $i$, $j\notin P$,
\[ c_j(P) - c_i(P) = (8^{j-1}-8^{i-1})\biggl(-1+2\sum_{\substack{p\in P\\p>j}}(-1)^{p-1}\biggr) + E \]
where the error-term $E$ has $\abs{E}\leq\frac{4}{7}8^{j-1}$.
\end{lemma}

\begin{proof}
Consider the terms in $c_j(P) - c_i(P)$.  There is a constant
$-(8^{j-1}-8^{i-1})$ and all other terms in $c_j(P) - c_i(P)$ are indexed by a $p\in P$
of three possible kinds, $p>j$, $p<i$, and $j>p>i$.
In the first case, when $p>j$, each $p\in P$ contributes
\[ 2(-1)^{p-1}(8^{j-1}-8^{i-1}) \]
to $c_j(P) - c_i(P)$.  In the second case, when $p<i$, each $p\in P$ contributes
\[ 2(-1)^{j-1}8^{p-1} - 2(-1)^{i-1}8^{p-1} \]
which has absolute value at most $4\cdot8^{p-1}$.
In the third case, when $p<j$ and $p>i$, each $p\in P$
contributes
\begin{align*}
2(-1)^{j-1}8^{p-1}-2(-1)^{p-1}8^{i-1}
\end{align*}
which has absolute value at most (since $i\leq p-1$)
\begin{align*}
2(8^{p-1}+8^{i-1}) \leq 2(8^{p-1}+8^{p-2}) = \frac{9}{4} 8^{p-1} < 4 \cdot 8^{p-1} .
\end{align*}
The constant term and the terms in the first case sum to
the non-error terms in the lemma.
The terms in the second and third cases contribute to the error term, and they total to
at most $\sum_{p<j}4\cdot 8^{p-1}\leq 4\frac{8^{j-1}-1}{8-1}<\frac{4}{7}8^{j-1}$. \qed
\end{proof}

\begin{lemma}\label{lem:cdiffbound}
For $i<j$ with $i$, $j\notin P$,
\[ \abs{c_j(P) - c_i(P)} > \frac{1}{4}8^{j-1} . \]
\end{lemma}

\begin{proof}
By the reverse triangle inequality,
\begin{align*}
\abs{c_j(P) - c_i(P)} \geq \abs[\Bigg]{\abs[\bigg]{(8^{j-1}-8^{i-1})\biggl(-1+2\sum_{\substack{p\in P\\p>j}}(-1)^{p-1}\biggr)} - \abs{E}} .
\end{align*}
The large parenthesized expression is an odd integer and therefore at least 1 in absolute value.
Also, $8^{j-1}-8^{i-1}\geq 8^{j-1}-8^{j-2} = \frac{7}{8}8^{j-1}$
is thus larger than $\abs{E}\leq\frac{4}{7}8^{j-1}$.  Thus,
\[
\abs{c_j(P) - c_i(P)} \geq \frac{7}{8}8^{j-1} - \frac{4}{7}8^{j-1} = \frac{17}{56}8^{j-1} > \frac{1}{4}8^{j-1} . \tag*{\qed}
\]
\end{proof}

\begin{lemma}\label{lem:err}
For $i<j$ with $i$, $j\notin P$,
\[ \abs{\epsilon_j(P) - \epsilon_i(P)} < \frac{1}{4}Q8^{j-1} . \]
\end{lemma}

\begin{proof}
Since $\abs{\epsilon_j(P)}\leq Q8^{j-2}$ we have
\[ \abs{\epsilon_j(P) - \epsilon_i(P)} \leq Q8^{j-2} + Q8^{j-3} = \frac{9}{64}Q8^{j-1} < \frac{1}{4}Q8^{j-1} . \tag*{\qed} \]
\end{proof}

\begin{proposition}
For all $i<j$ with $i$, $j\notin P$,
\begin{align*}
\norm{\proj_{P^\bot}(\b_i)}^2<\norm{\proj_{P^\bot}(\b_j)}^2 &\quad\text{if and only if}\quad c_i(P)<c_j(P) \\
&\quad\text{if and only if}\quad 1\leq \sum_{\substack{p\in P\\p>j}}(-1)^{p-1} .
\end{align*}
\end{proposition}

\begin{proof}
The difference $\norm{\proj_{P^\bot}(\b_j)}^2-\norm{\proj_{P^\bot}(\b_i)}^2$ is
\begin{align*}
\frac{2n^2Q}{n^2+\abs{P}}\bigl(c_j(P)-c_i(P)\bigr) + \bigl(\epsilon_j(P) - \epsilon_i(P)\bigr),
\end{align*}
but the latter parenthesized expression cannot change the sign of this expression since
by Lemma~\ref{lem:err} it has absolute value at most $\frac{1}{4}Q8^{j-1}$, while the first expression has
a larger absolute value since
$\frac{2n^2Q}{n^2+\abs{P}}\abs{c_j(P)-c_i(P)}>Q\frac{1}{4}8^{j-1}$ by Lemma~\ref{lem:cdiffbound} and $\abs{P}\leq n^2$.
Thus $\norm{\proj_{P^\bot}(\b_j)}^2-\norm{\proj_{P^\bot}(\b_i)}^2$ is nonzero and matches the sign of
$c_j(P)-c_i(P)$, and the first equivalence statement in the proposition follows.

For the second equivalence statement, by Lemma~\ref{lem:cdiff} the difference
$c_j(P)-c_i(P)$ is
\[ (8^{j-1}-8^{i-1})\biggl(-1+2\sum_{\substack{p\in P\\p>j}}(-1)^{p-1}\biggr) + E \]
where $E$ cannot change the sign of this expression since
it has absolute value at most $\frac{4}{7}8^{j-1}$, while the first expression has
a larger absolute value of at least $8^{j-1}-8^{i-1}\geq \frac{7}{8}8^{j-1}$.
Since $8^{j-1}-8^{i-1}$ is positive, the sign of $c_j(P)-c_i(P)$ matches the sign of
the large parenthesized expression.  It is positive exactly when
\[ 0 < -1+2\sum_{\substack{p\in P\\p>j}}(-1)^{p-1}, \quad\text{or}\quad \frac{1}{2} < \sum_{\substack{p\in P\\p>j}}(-1)^{p-1} . \]
This is equivalent to the statement in the proposition since the sum is an integer. \qed
\end{proof}

\bibliographystyle{plainurl}
\bibliography{references}

\end{document}